\documentclass[conference]{IEEEtran}
\IEEEoverridecommandlockouts
\usepackage[bottom=1.02in,top=0.71in,left=0.64in,right=0.64in]{geometry}
\usepackage{amsmath}
\usepackage{amsfonts}
\usepackage{amssymb}
\usepackage{mathtools}  
\usepackage{amsthm}
\usepackage{algorithm}
\usepackage{algorithmic}
\usepackage{booktabs}
\usepackage{subfigure}
\usepackage{tabulary}
\usepackage{footnote}
\usepackage[export]{adjustbox}
\usepackage{booktabs}
\usepackage[justification=centering]{caption}
\usepackage{comment}

\usepackage{cases}
\usepackage{graphicx}
\usepackage{cite}
\usepackage{multicol}
\usepackage{xcolor}
\usepackage{graphicx}
\graphicspath{{./}{figures/}}
\newcommand\numeq[1]%
  {\stackrel{\scriptscriptstyle(\mkern-1.5mu#1\mkern-1.5mu)}{=}}
\usepackage{stfloats}
\usepackage{cuted}
\usepackage{lipsum}  

\usepackage{dsfont}
\usepackage{amsmath,amssymb}

\usepackage{optidef}
\usepackage{amsmath}
\usepackage{needspace}

\title{PI-DANN: Physics-Informed Domain-Adversarial Networks for Zero-Shot Cross-Domain Wi-Fi Sensing}

 \author{\text{Tianchen Ma}\IEEEauthorrefmark{1}, \text{Xuli Chen\IEEEauthorrefmark{1}, \text{Zisheng Gong}, \text{Liu Cao},  \text{Lyutianyang Zhang}}, \text{Ming Gan}

\vspace{-1cm}

 \thanks{\IEEEauthorrefmark{1}Both authors contributed equally to this work. TianChen Ma, Xuli Chen, Zisheng Gong, and Liu Cao are with both City University of Hong Kong (Dongguan), Dongguan, China, and City University of Hong Kong, Hong Kong (e-mail:\{72515856, 72516066, 72404185, liu.cao\}@cityu-dg.edu.cn). Lyutianyang Zhang is with the School of Microelectronics and Communication Engineering, Chongqing
University, Chongqing, China (email: zhanglyutianyang@cqu.edu.cn). Ming Gan is with Huawei Technologies Co., Ltd, China (email: ming.gan@huawei.com).}

\thanks{This work is partly supported by the Guangdong-Hong Kong Universities ``1+1+1" Joint Research Collaboration Scheme - General Program. This work is also partly supported by the Youth Innovation Talent Project of Guangdong Provincial Universities (Grant No. 2025KQNCX17).}
}

\begin{document}

\maketitle
\thispagestyle{empty}
\begin{abstract}
Device-free human activity recognition (HAR) via Wi-Fi Channel State Information (CSI) is fundamentally restricted by domain shift. Traditional Unsupervised Domain Adaptation (UDA) and state-of-the-art statistical models suffer from a fatal Semantic Feature Stripping flaw: in the aggressive attempt to scrub dominant spatial multipath noise, the networks inadvertently eradicate the weak, motion-induced Doppler semantics. To overcome this, we propose a Physics-Informed Domain-Adversarial Neural Network (PI-DANN) which pioneers the structural disentanglement of spatial-temporal features by explicitly anchoring a temporal Transformer's latent space to the deterministic Autocorrelation Function (ACF) of the signal power. This physical anchor preserves periodic kinematic mechanics while the adversarial game scrubs environmental biases. Comprehensive evaluations demonstrate PI-DANN's overwhelming superiority: it stabilizes the adversarial minimax game over 500 epochs without mode collapse. Most notably, PI-DANN achieves 99.6\% task accuracy on the unseen Domain, demonstrating promising zero-shot generalization capabilities. The model maintains high performance when evaluated on intermediate-complexity multipath conditions, fundamentally transcending the ``feature collapse" trap of purely data-driven methods.
\end{abstract}


The ubiquitous deployment of Wi-Fi infrastructures has catalyzed device-free human activity recognition (HAR) \cite{ma2019wifi, restuccia2021ieee}. By analyzing Channel State Information (CSI), researchers can capture fine-grained kinematics without privacy-invasive cameras or wearables. However, commercial deployment is severely hindered by \textit{domain shift} \cite{jiang2018towards}. Purely data-driven models overfit to specific spatial Power Delay Profiles (PDP) and hardware distortions, degrading catastrophically in unseen environments \cite{wang2025survey}.

Existing solutions rely on data-driven transfer learning or explicit physical modeling. Data-driven methods like Siamese metric learning, e.g., CrossFi \cite{zhao2025crossfi}, require cumbersome pair-wise data and struggle in novel environments. Meanwhile, meta-learning approaches necessitate few-shot target labels, fundamentally breaking the zero-shot paradigm. State-of-the-art architectures like Wi-ViTAL \cite{li2026wivital} employ Vision Transformers with adversarial learning. However, as statistical "black boxes," they suffer from a fatal flaw in RF sensing: \textit{Semantic Feature Stripping}. In aggressively scrubbing spatial multipath biases, these networks inadvertently eradicate the weak, motion-induced Doppler semantics alongside the noise. 

In contrast, physical models like Widar3.0 \cite{zheng2019zero} extract environment-independent Body Velocity Profiles (BVP). While rigorous, such heuristic estimations rely on strict trajectory assumptions, rendering them brittle in severe Non-Line-of-Sight (NLoS) environments with extreme multipath fading. To transcend both brittle heuristics and black-box statistics, we propose \textbf{PI-DANN}, a Physics-Informed Domain-Adversarial Neural Network, extending the emerging physics-informed paradigm to RF sensing \cite{shang2025rinn}. We treat cross-domain HAR as a physical signal disentanglement process. By introducing the Autocorrelation Function (ACF) of the sanitized signal as a deterministic physical prior, PI-DANN establishes an unshakable mathematical anchor for kinematic Doppler periodicity. Specifically, we bifurcate a Temporal Transformer's output: the global class token drives an adversarial minimax game to scrub spatial biases, while pristine sequence features are routed to a physical regression branch to strictly preserve environment-agnostic motion semantics.

The primary contributions of this paper are summarized as follows:
\begin{itemize}
    \item \textbf{Physics-Informed Structural Disentanglement:} We integrate a physical regression branch that explicitly anchors the latent space to the ACF prior. This successfully protects motion semantics from being washed out, fundamentally overcoming the semantic feature stripping dilemma.
    \item \textbf{Robust Zero-Shot Domain Generalization \& The A-Distance Paradox:} PI-DANN achieves 99.6\% task accuracy on the unseen Domain 2 ($\tau_{\text{rms}}=30$ ns), demonstrating robust zero-shot generalization across intermediate multipath profiles without any target labels. Crucially, we identify the \textit{A-Distance Paradox}—our model achieves task-aware feature disentanglement by tightly aligning the task manifold while maintaining a high global Proxy A-Distance (preserving environment-specific spatial signatures). This transcends the "feature collapse" trap of conventional domain adaptation.
    \item \textbf{High-Fidelity Physics-Based Simulator:} We develop a realistic CSI simulator incorporating continuous multipath PDPs and severe RF distortions to provide a strictly controlled testbed for evaluating extreme cross-domain generalizations.
\end{itemize}

The remainder of this paper is organized as follows: Section II formulates the Wi-Fi PHY principles and establishes the deterministic ACF prior. Section III details the structural design and joint adversarial optimization of the PI-DANN framework. Section IV presents the performance evaluations. Finally, Section V concludes this work.
\section{System Model and Physical Formulation}

{\setlength{\abovedisplayskip}{4pt}
\setlength{\belowdisplayskip}{4pt}

\begin{figure*}[t] 
    \centering
    \includegraphics[width=\textwidth]{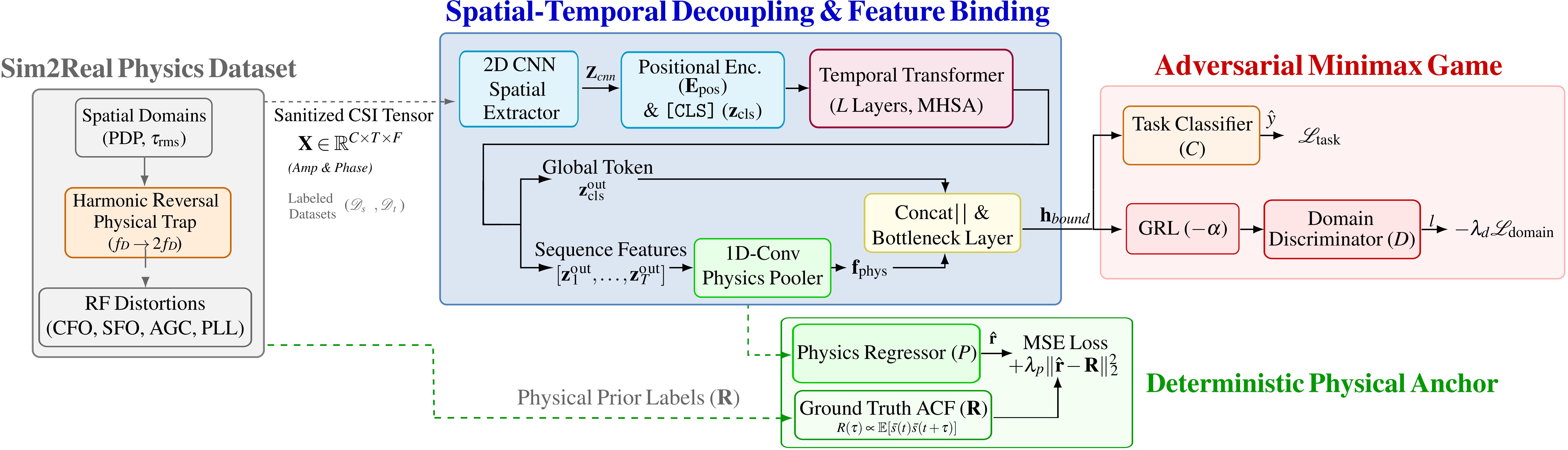}
    \caption{PI-DANN System Framework and Feature Disentanglement Architecture.}
    \label{fig:system_framework}
     \vspace{-0.5cm} 
\end{figure*}

}

PI-DANN structurally decouples stochastic spatial features from invariant kinematic physics, forcefully binding the extracted physical prior to the semantic space. As illustrated in Fig. \ref{fig:system_framework}, it comprises three modules: 1) a \textbf{Physics-Driven Data Generator} synthesizing diverse domains and physical traps to yield Ground Truth ACF $\mathbf{R}$; 2) a \textbf{Spatial-Temporal Feature Decoupler} extracting and concatenating a physical representation ($\mathbf{f}_{\text{phys}}$) with a semantic token ($\mathbf{z}_{\text{cls}}^{\text{out}}$) from the CSI tensor $\mathbf{X}$; and 3) a \textbf{Joint Minimax Optimization Problem} aligning domains via an adversarial game, regularized by a Deterministic Physical Anchor. We first formulate the Wi-Fi PHY principles—multipath profiles, Doppler modulations, and RF impairments—to justify this approach.

\subsection{PHY-Layer Multipath Channel Formulation}
In IEEE 802.11 OFDM systems \cite{restuccia2021ieee,zhang2025cross}, the received signal is heavily distorted by indoor multipath propagation. Let $h(\tau, t)$ denote the continuous-time Channel Impulse Response (CIR). For a static base environment devoid of human motion, the CIR is time-invariant and can be characterized by its Power Delay Profile (PDP) \cite{ma2019wifi}. We model the discrete multi-path taps using a standard exponential decay function. Let $a_p$ and $\tau_p$ denote the complex attenuation and propagation delay of the $p$-th path, respectively. The expected power of the $p$-th tap decays as:
\begin{equation}
    \mathbb{E} \left[ |a_p|^2 \right] = \Omega_0 \exp \left( - \frac{\tau_p}{\tau_{\text{rms}}} \right)
\end{equation}
where $\Omega_0$ is the normalization constant and $\tau_{\text{rms}}$ is the root-mean-square delay spread, which acts as a unique spatial domain fingerprint. Applying the Fourier Transform to the static CIR yields the frequency response $H_{\text{static}}(k)$ for the $k$-th subcarrier as the sum of all delayed multipath components.

\subsection{Kinematic Micro-Doppler Modulation and RF Impairments}
Human kinematics introduce dynamic, time-varying multipath components. Treating the human body as a constellation of $B$ rigid scattering centers, the dynamic movement alters the path lengths, inducing distinct Micro-Doppler frequency shifts \cite{qian2018widar2}. Let $v_b(t)$ denote the radial velocity of the $b$-th body part, and $\lambda$ denote the carrier wavelength. The instantaneous Doppler shift is $f_{D,b}(t) = \frac{2 v_b(t)}{\lambda}$.

The aggregated kinematic modulation envelope, $m(t)$, is the coherent superposition of these dynamic reflections:
\begin{equation}
    m(t) = \sum_{b=1}^{B} A_b \exp \left( j \frac{4\pi}{\lambda} \int_{0}^{t} v_b(u) \cos(\theta_b(u)) du \right)
\end{equation}
where $A_b$ is the reflection coefficient and $\theta_b(u)$ is the angle of arrival of the $b$-th scatterer. Assuming the power of the static environment reflections significantly dominates the dynamic human reflections, the overall dynamic channel response can be approximated as the static baseline modulated by the kinematic envelope:
\begin{equation}
    H_{\text{dynamic}}(k, t) \approx H_{\text{static}}(k) \left[ 1 + m(t) \right]
\end{equation}

Crucially, in commercial transceivers, this exceedingly weak kinematic signal $m(t)$ is obfuscated by severe RF front-end non-idealities. Let $\Delta f_c$ and $\Delta f_s$ denote the Carrier Frequency Offset (CFO) and Sampling Frequency Offset (SFO), respectively. The non-linear Phase-Locked Loop (PLL) noise is modeled as a Wiener process $\Phi_{\text{PLL}}(t)$. Furthermore, the Automatic Gain Control (AGC) state introduces abrupt amplitude scaling $G_{\text{AGC}}(t)$. The raw, distorted CSI captured at the receiver is mathematically expressed as:
\begin{equation}
    Y(k, t) = G_{\text{AGC}}(t) H_{\text{dynamic}}(k, t) e^{j \Phi_{\text{err}}(k, t)} + N(k, t)
\end{equation}
where $N(k, t)$ is the additive white Gaussian noise (AWGN) and the aggregated phase error is:
\begin{equation}
    \Phi_{\text{err}}(k, t) = 2\pi \Delta f_c t + 2\pi \Delta f_s \left( \frac{k}{N_{\text{fft}}} \right) t + \Phi_{\text{PLL}}(t)
\end{equation}

\subsection{Phase Sanitization and Deterministic ACF Prior}
Before extracting the physical prior, we sanitize the distorted raw CSI, $Y(k, t)$. By performing linear regression on the unwrapped phases of pilot subcarriers, we estimate and compensate for phase errors \cite{zheng2019zero}, yielding the sanitized CSI $\tilde{Y}(k, t) = |Y(k, t)| e^{j(\angle Y(k, t) - \hat{\Phi}_{\text{err}}(k, t))}$.

To establish an unshakeable mathematical anchor, we first extract the subcarrier-averaged signal power $s(t) = \frac{1}{N_{\text{sub}}} \sum_k |\tilde{Y}(k, t)|^2$. This operation mitigates subcarrier-specific frequency-selective anomalies and isolates the amplitude fluctuations induced by the dynamic kinematic multipath. The expected normalized Autocorrelation Function (ACF) at time lag $\tau$ is defined as:
\vspace{-0.2cm}
\begin{equation}
    R(\tau) = \frac{\mathbb{E} \left[ \bar{s}(t) \bar{s}(t+\tau) \right]}{\mathbb{E} \left[ \bar{s}(t)^2 \right] + \epsilon}
\end{equation}
where $\bar{s}(t)$ is the mean-centered signal power. While the raw $Y(k, t)$ is highly entangled with the domain-specific spatial PDP, the ACF mathematical operation fundamentally suppresses uncorrelated stochastic noises and neutralizes static spatial offsets. Consequently, $R(\tau)$ is governed strictly by the periodic integral of the Doppler shifts, serving as a deterministic, environment-independent physical prior.

In practical digital implementation, given a finite sequence of $N$ temporal packets, the empirical discrete ACF for a time lag index $m$ is estimated as:
\begin{equation}
    \hat{R}[m] = \frac{1}{N - m} \sum_{n=0}^{N-m-1} \bar{s}[n] \bar{s}[n+m]
\end{equation}
This deterministic sequence $\mathbf{\hat{R}} \in \mathbb{R}^M$ forms the ground-truth physical anchor that the neural regressor is enforced to reconstruct.

\section{Proposed PI-DANN Framework and Optimization}

The mathematical formulations of these modules and the optimization problem are introduced below.

The initial stage employs a 2D CNN as a spatial extractor to capture multi-carrier heatmap correlations. The output is flattened to yield a temporal sequence of spatial embeddings $\mathbf{Z}_{\text{cnn}} \in \mathbb{R}^{T \times d_{\text{model}}}$.

To model the long-range temporal Doppler dynamics, we introduce a Temporal Transformer encoder $E_{\text{tmp}}$ \cite{koo2025dual}. We prepend a learnable global class token, $\mathbf{z}_{\text{cls}} \in \mathbb{R}^{1 \times d_{\text{model}}}$, and inject sine-cosine Positional Encodings $\mathbf{E}_{\text{pos}}$ to preserve temporal causality:
\vspace{-0.2cm}
\begin{equation}
    \mathbf{Z}_0 = [\mathbf{z}_{\text{cls}}, \mathbf{Z}_{\text{cnn}}] + \mathbf{E}_{\text{pos}}
\end{equation}

The sequence is processed through $L$ Transformer layers utilizing a Multi-Head Self-Attention (MHSA) mechanism and a Feed-Forward Network (FFN). The MHSA module linearly projects the input sequence into queries ($Q$), keys ($K$), and values ($V$) via learnable weight matrices $W^Q, W^K, W^V \in \mathbb{R}^{d_{\text{model}} \times d_k}$:
\begin{equation}
    Q = \mathbf{Z}_{l-1}W^Q, \quad K = \mathbf{Z}_{l-1}W^K, \quad V = \mathbf{Z}_{l-1}W^V
\end{equation}
The scaled dot-product attention is then computed to dynamically weight the temporal sequence, effectively capturing the periodic Doppler harmonics across distant time steps:
\begin{equation}
    \text{Attention}(Q, K, V) = \text{softmax}\left(\frac{QK^T}{\sqrt{d_k}}\right)V
\end{equation}
For the $l$-th layer ($l = 1, \dots, L$), the overall transformations are:
\begin{equation}
    \tilde{\mathbf{Z}}_l = \text{MHSA}(\text{LN}(\mathbf{Z}_{l-1})) + \mathbf{Z}_{l-1}
\end{equation}
\begin{equation}
    \mathbf{Z}_l = \text{FFN}(\text{LN}(\tilde{\mathbf{Z}}_l)) + \tilde{\mathbf{Z}}_l
\end{equation}
where $\text{LN}(\cdot)$ denotes Layer Normalization.

Let $\mathbf{Z}_L = [\mathbf{z}_{\text{cls}}^{\text{out}}, \mathbf{z}_1^{\text{out}}, \dots, \mathbf{z}_T^{\text{out}}]$ denote the final output. A critical algorithmic innovation lies in our \textit{mandatory physical binding}. Rather than allowing the global token to bypass physical constraints, we extract a condensed physical feature representation $\mathbf{f}_{\text{phys}} = \text{Pool1D}([\mathbf{z}_1^{\text{out}}, \dots, \mathbf{z}_T^{\text{out}}])$. This physical feature is then concatenated with the global semantic token to form a bound representation, which is passed through a bottleneck layer:
\begin{equation}
    \mathbf{h}_{\text{bound}} = \text{Bottleneck}\left([\mathbf{z}_{\text{cls}}^{\text{out}} \parallel \mathbf{f}_{\text{phys}}]\right)
\end{equation}
This structural concatenation ensures that the downstream task and domain classifiers cannot exploit statistical shortcuts; they are mathematically forced to base their decisions on features imprinted with kinematic physics.

The bound token $\mathbf{h}_{\text{bound}}$ is fed into a Task Classifier ($C$) and a Domain Discriminator ($D$). The Task Classifier ensures accurate HAR exclusively on the labeled source domain:
\begin{equation}
    \mathcal{L}_{\text{task}} = - \mathbb{E}_{(\mathbf{X}_s, y_s) \sim \mathcal{D}_s} \sum_{c=1}^{C_{\text{task}}} \mathbb{I}_{[y_s = c]} \log \left( C_c(\mathbf{h}_{\text{bound}, s}) \right)
\end{equation}

Conversely, the Domain Discriminator aims to identify the spatial origin of $\mathbf{h}_{\text{bound}}$ via marginal distribution alignment \cite{liu2024wisr}:
\begin{equation}
    \mathcal{L}_{\text{domain}} = - \mathbb{E}_{\mathbf{X} \sim \mathcal{D}_s \cup \mathcal{D}_t} \sum_{d=0}^{1} \mathbb{I}_{[l_x = d]} \log \left( D_d(\mathbf{h}_{\text{bound}}) \right)
\end{equation}
where $l_x \in \{0, 1\}$ is the domain label. A Gradient Reversal Layer (GRL) \cite{11563497} is inserted between the bottleneck and the discriminator, explicitly scaling the backward gradients by $-\alpha$ during the optimization of the feature extractor. 

To circumvent Semantic Feature Stripping, the Physics-Informed Regressor ($P$) \cite{shang2025rinn,11096953} processes the physical features $\mathbf{f}_{\text{phys}}$. Crucially, because kinematic laws are universal and environment-agnostic, the physical constraint must not be limited to the source domain. We impose an MSE loss between the predicted kinematic lags $\hat{\mathbf{r}} = P(\mathbf{f}_{\text{phys}})$ and the theoretical ACF prior $\mathbf{R}$ across the \textit{entire} dataset (both source and target domains):
\begin{equation}
    \mathcal{L}_{\text{physics}} = \mathbb{E}_{\mathbf{X} \sim \mathcal{D}_s \cup \mathcal{D}_t} \left[ \| P(\mathbf{f}_{\text{phys}}) - \mathbf{R} \|^2_2 \right]
\end{equation}
Applying this constraint to the target domain $\mathcal{D}_t$ is the fundamental mechanism that breaks the conditional distribution shift (e.g., multipath harmonic reversals) in unseen environments.

The PI-DANN framework is trained end-to-end via a non-cooperative minimax problem. The global objective function and its operational constraints are defined as:
\begin{align}
    \min_{\theta_E, \theta_C, \theta_P} \max_{\theta_D} \quad & \mathcal{L}_{\text{task}} + \lambda_p \mathcal{L}_{\text{physics}} - \lambda_d \mathcal{L}_{\text{domain}} \label{eq:minimax_obj} \\
    \text{s.t.} \quad \text{C1:} \quad & \lambda_p > 0, \quad \lambda_d > 0, \nonumber \\
    \text{C2:} \quad & 0 \leq \alpha(p) < 1, \quad \forall p \in [0, 1], \nonumber \\
    \text{C3:} \quad & 0 \leq C_c(\mathbf{h}_{\text{bound}}) \leq 1, \quad \sum_{c=1}^{C_{\text{task}}} C_c(\mathbf{h}_{\text{bound}}) = 1, \nonumber \\
    \text{C4:} \quad & 0 \leq D_d(\mathbf{h}_{\text{bound}}) \leq 1, \quad \sum_{d=0}^{1} D_d(\mathbf{h}_{\text{bound}}) = 1, \nonumber
\end{align}
\noindent where the Constraint C1 guarantees the positive scaling of the physical anchor and adversarial penalty. Constraint C2 bounds the dynamic GRL annealing parameter $\alpha$, driven by the normalized training progress $p$. Constraints C3 and C4 strictly confine the outputs to the valid probability simplex. The joint training procedure is iteratively executed as detailed in Algorithm \ref{alg:pidann}.

\begin{algorithm}[htbp]
\caption{Joint Minimax Training of PI-DANN}
\label{alg:pidann}
\begin{algorithmic}[1]
\renewcommand{\algorithmicrequire}{\textbf{Input:}}
\renewcommand{\algorithmicensure}{\textbf{Output:}}
\REQUIRE Source data $\mathcal{D}_s$, Target data $\mathcal{D}_t$, Max Epochs $E$.
\ENSURE Optimal parameters $\theta_E, \theta_C, \theta_P, \theta_D$.
\STATE \textbf{Initialize} network parameters.
\STATE $T_{\text{total}} \leftarrow E \times \text{iterations\_per\_epoch}$
\STATE Current step $t \leftarrow 0$.
\FOR{epoch $e = 1$ \TO $E$}
    \FOR{mini-batch $(\mathbf{X}_s, y_s, \mathbf{R}_s) \in \mathcal{D}_s$ and $(\mathbf{X}_t, \mathbf{R}_t) \in \mathcal{D}_t$}
        \STATE \textit{// 1. Dynamic Adversarial Annealing}
        \STATE Progress $p \leftarrow t / T_{\text{total}}$
        \STATE $\alpha \leftarrow \frac{2}{1 + \exp(-5 \cdot p)} - 1$
        
        \STATE \textit{// 2. Forward Extraction and Mandatory Binding}
        \STATE $\mathbf{h}_{\text{bound}, s}, \mathbf{f}_{\text{phys}, s} \leftarrow E_{\text{spa,tmp}}(\mathbf{X}_s; \theta_E)$
        \STATE $\mathbf{h}_{\text{bound}, t}, \mathbf{f}_{\text{phys}, t} \leftarrow E_{\text{spa,tmp}}(\mathbf{X}_t; \theta_E)$
        
        \STATE \textit{// 3. Branch Predictions (Physics applied to BOTH domains)}
        \STATE $\hat{y}_s \leftarrow C(\mathbf{h}_{\text{bound}, s}; \theta_C)$
        \STATE $\hat{\mathbf{r}}_s, \hat{\mathbf{r}}_t \leftarrow P(\mathbf{f}_{\text{phys}, s}; \theta_P), P(\mathbf{f}_{\text{phys}, t}; \theta_P)$
        \STATE $\hat{l}_s, \hat{l}_t \leftarrow D(\mathbf{h}_{\text{bound}, s}; \theta_D), D(\mathbf{h}_{\text{bound}, t}; \theta_D)$
        
        \STATE \textit{// 4. Compute Loss}
        \STATE Compute $\mathcal{L}_{\text{task}}$, $\mathcal{L}_{\text{domain}}$, and Full-Domain $\mathcal{L}_{\text{physics}}$
        
        \STATE \textit{// 5. Minimax Gradient Update}
        \STATE $\theta_C \leftarrow \theta_C - \eta \nabla_{\theta_C} \mathcal{L}_{\text{task}}$
        \STATE $\theta_P \leftarrow \theta_P - \eta \nabla_{\theta_P} \mathcal{L}_{\text{physics}}$
        \STATE $\theta_D \leftarrow \theta_D - \eta \nabla_{\theta_D} \mathcal{L}_{\text{domain}}$
        \STATE $\theta_E \leftarrow \theta_E - \eta \nabla_{\theta_E} \left( \mathcal{L}_{\text{task}} + \lambda_p \mathcal{L}_{\text{physics}} - \alpha \lambda_d \mathcal{L}_{\text{domain}} \right)$
        
        \STATE $t \leftarrow t + 1$
    \ENDFOR
\ENDFOR
\end{algorithmic}
\end{algorithm}
\section{Performance Evaluation}
\vspace{-0.1cm}

To evaluate PI-DANN under extreme RF conditions, we generate a large-scale dataset across three diverse domains. Domain 0 (source) mimics a confined room ($\tau_{\text{rms}} = 15$ ns, $6$ taps), and Domain 1 (target) simulates a spacious office ($\tau_{\text{rms}} = 50$ ns, $14$ taps), comprising 10,000 mixed samples. To validate Zero-Shot Domain Generalization \cite{wang2025survey}, we independently generate an unseen Domain 2 (medium conference room, $\tau_{\text{rms}} = 30$ ns, $10$ taps) with 3,000 test samples. Severe RF hardware distortions (CFO, SFO, AGC leaps, PLL phase noise) are dynamically injected. To rigorously test immunity to negative transfer, we introduce a severe physical trap: \textit{Multipath Harmonic Reversal}. While fundamental frequencies dominate Domain 0, deep fading in Domain 1 severely attenuates them, causing the second harmonic to artificially dominate. This strict electromagnetic trap guarantees that statistical UDA methods \cite{zhao2025crossfi} will be catastrophically confused.

\begin{table}[htbp]
\centering
\caption{Simulation and Training Parameters}
\label{tab:sim_parameters}
\begin{tabular}{lc} 
\toprule
\textbf{Parameter} & \textbf{Value} \\
\midrule
Domain 0 (Source) $\tau_{\text{rms}}$ / Taps & 15 ns / 6 \\
Domain 1 (Target) $\tau_{\text{rms}}$ / Taps & 50 ns / 14 \\
Domain 2 (Unseen) $\tau_{\text{rms}}$ / Taps & 30 ns / 10 \\
Total Training Samples & 10,000 \\
Total Zero-Shot Test Samples & 3,000 \\
Optimizer & Adam \\
Learning Rate & $5 \times 10^{-4}$ \\
Weight Decay & $10^{-5}$ \\
Learning Rate Scheduler & Cosine Annealing \\
Total Training Epochs & 500 \\
\bottomrule

\end{tabular}
\vspace{-0.3cm}
\end{table}

PI-DANN is optimized via Adam ($\text{lr} = 5 \times 10^{-4}$, weight decay $= 10^{-5}$) with Cosine Annealing. To demonstrate the stability of our physics-informed minimax game, the network is trained end-to-end for \textbf{500 epochs}, a regime where vanilla DANNs typically suffer from mode collapse. The adaptation phase aims to eradicate spatial biases while preserving task separability. We utilize t-SNE to project the bottleneck features $\mathbf{h}_{\text{bound}}$. The main simulation and training parameters are summized in Talble I.

\begin{figure*}[t]
    \centering
    \begin{minipage}{0.33\textwidth}
        \centering
        \includegraphics[width=\linewidth, clip]{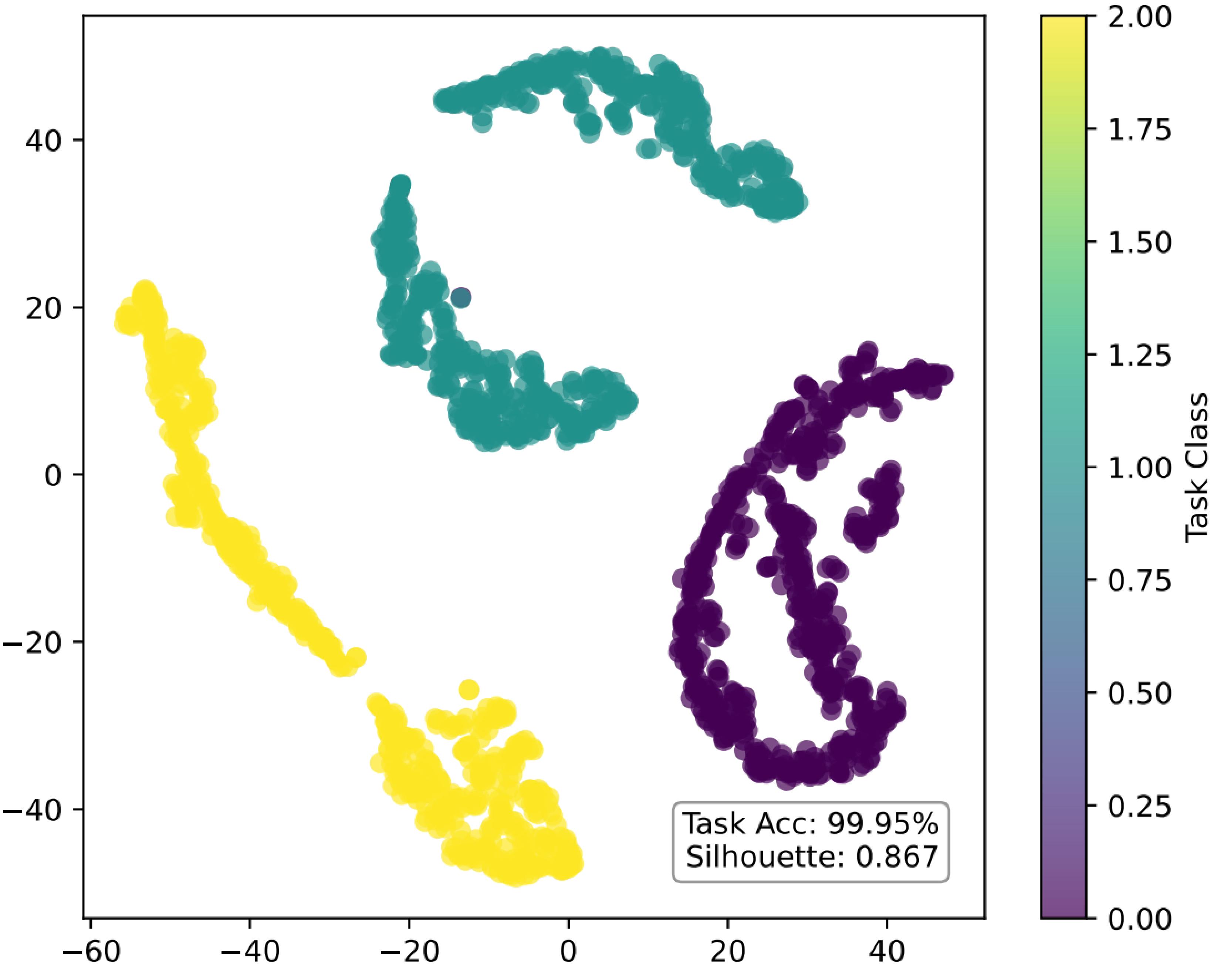}
        \centerline{\small (a) Task Clustering}
    \end{minipage}\hfill
    \begin{minipage}{0.34\textwidth}
        \centering
        \includegraphics[width=\linewidth, clip]{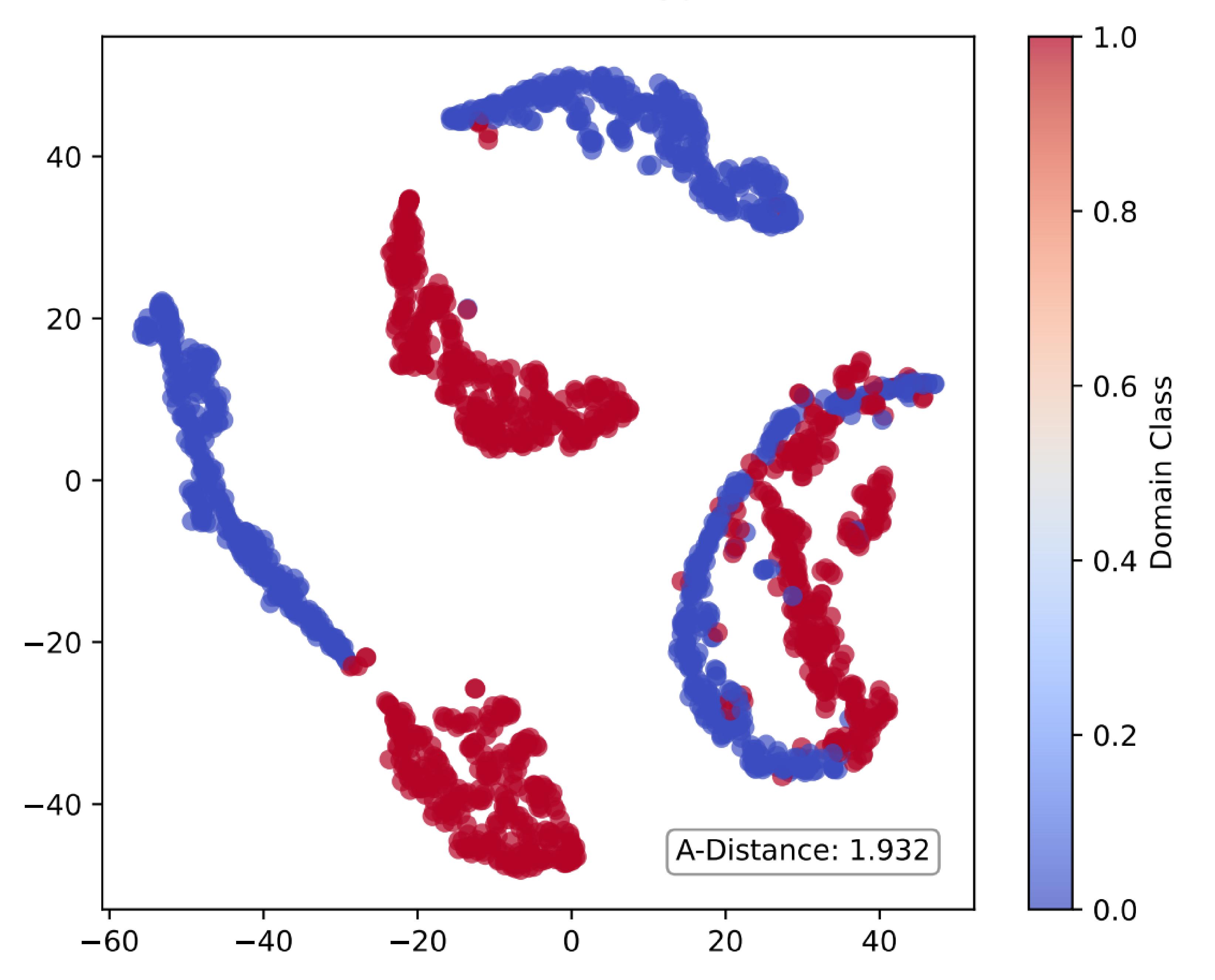}
        \centerline{\small (b) Domain Confusion ($\hat{d}_A=1.932$)}
    \end{minipage}\hfill
    \begin{minipage}{0.33\textwidth}
        \centering
        \includegraphics[width=\linewidth, clip]{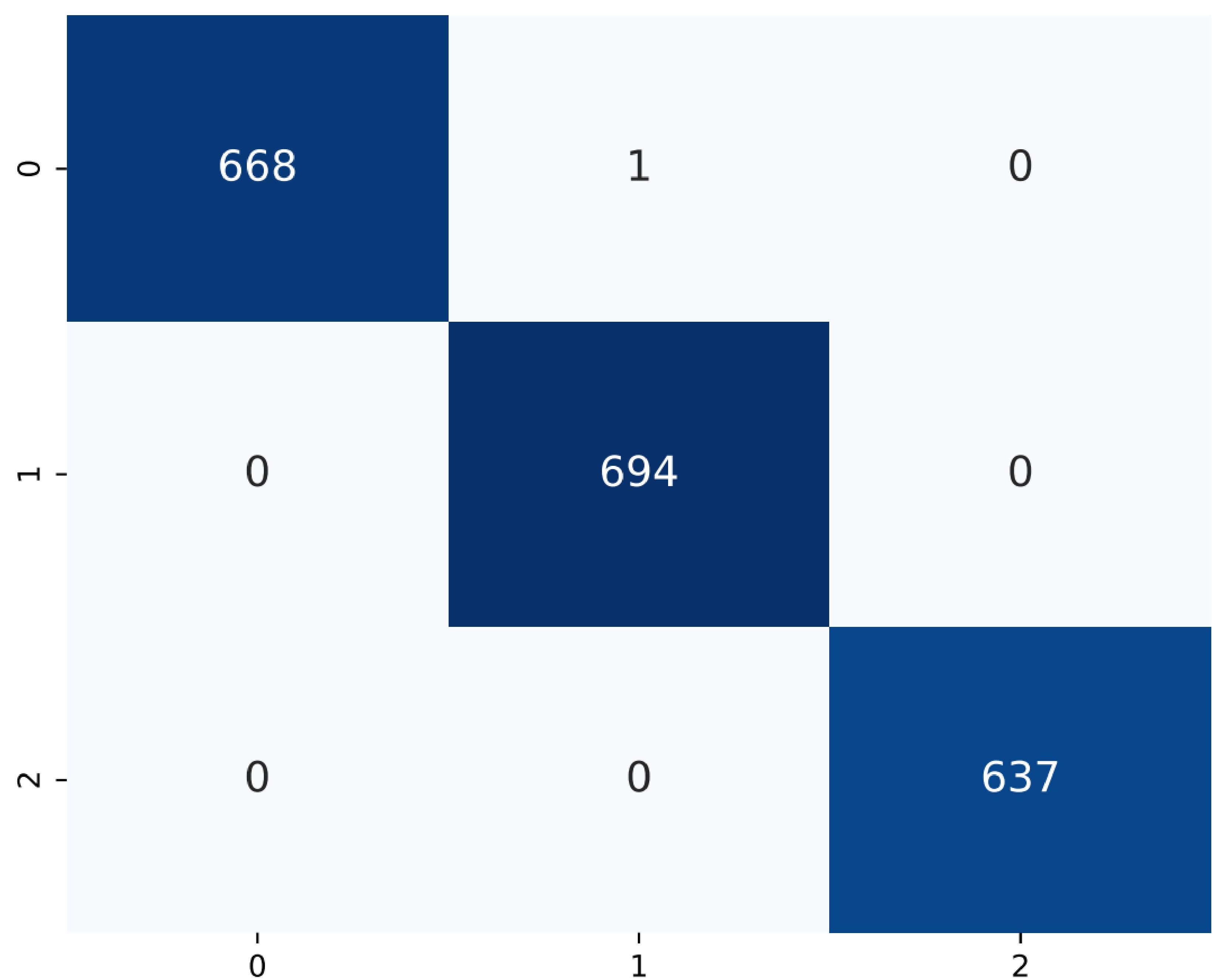}
        \centerline{\small (c) Confusion Matrix}
    \end{minipage}
    \caption{Latent space disentanglement and classification performance. }
    \label{fig:feature_manifold}
    \vspace{-0.5cm} 
\end{figure*}
%


As shown in Fig. \ref{fig:feature_manifold}(a), results indicate a cohesive task manifold (Silhouette score 0.867). However, unlike traditional UDA methods that force the Proxy A-Distance ($\hat{d}_A$) to zero, PI-DANN embraces the \textit{A-Distance Paradox}. As seen in Fig. \ref{fig:feature_manifold}(b), source and target domains remain largely distinguishable ($\hat{d}_A = 1.932$). This is not a failure; it proves the model actively refuses the "feature collapse" trap. By binding the ACF prior to the latent space, PI-DANN preserves unique environmental physics while aligning task decision boundaries. Furthermore, Fig. \ref{fig:feature_manifold}(c) confirms that motion semantics are shielded from adversarial destruction.

\begin{figure}[htbp]
    \centering
    \begin{minipage}{0.5\columnwidth}
        \centering
        \includegraphics[width=\linewidth, clip]{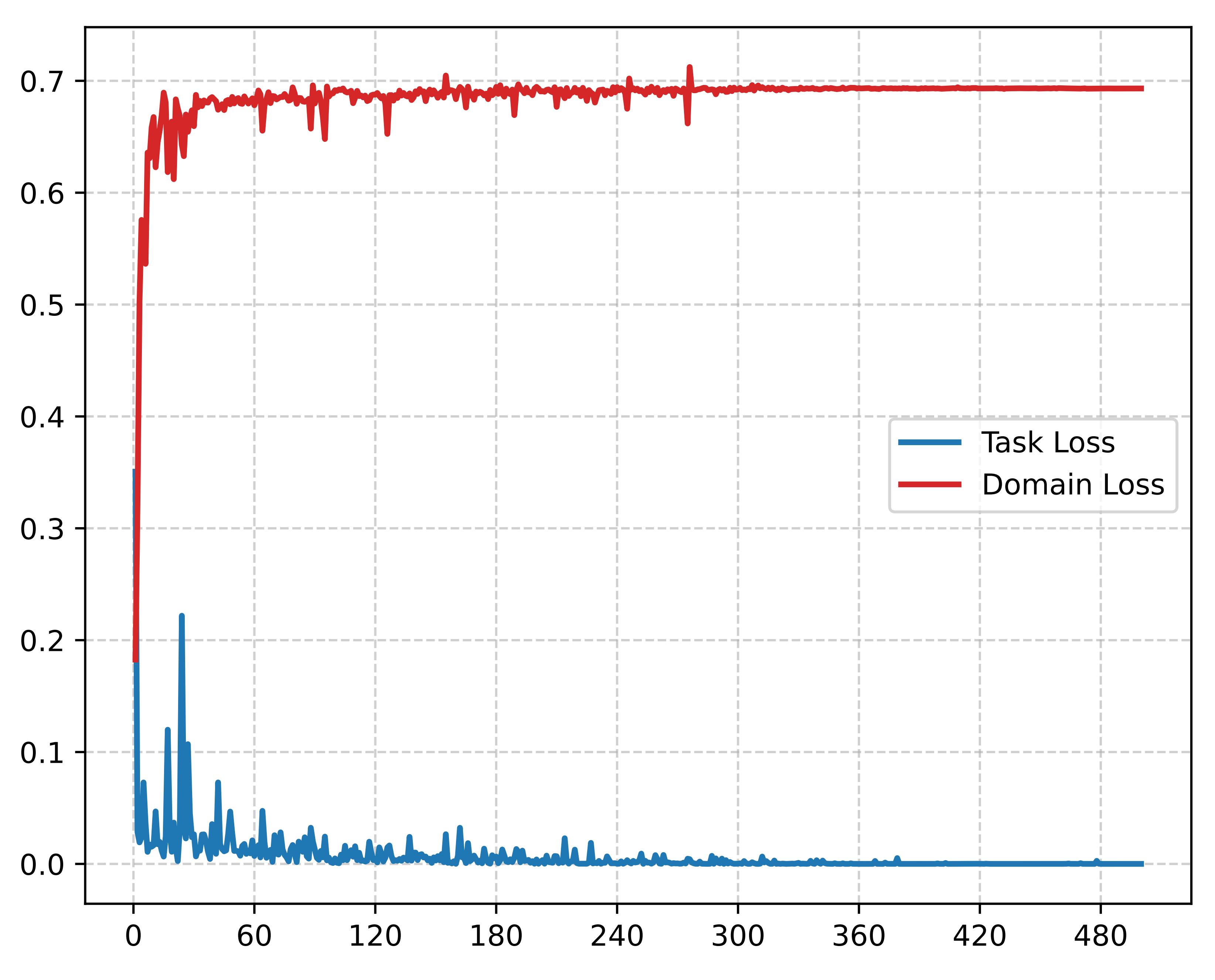}
        \centerline{\small (a) Loss Dynamics}
    \end{minipage}\hfill
    \begin{minipage}{0.5\columnwidth}
        \centering
        \includegraphics[width=\linewidth, clip]{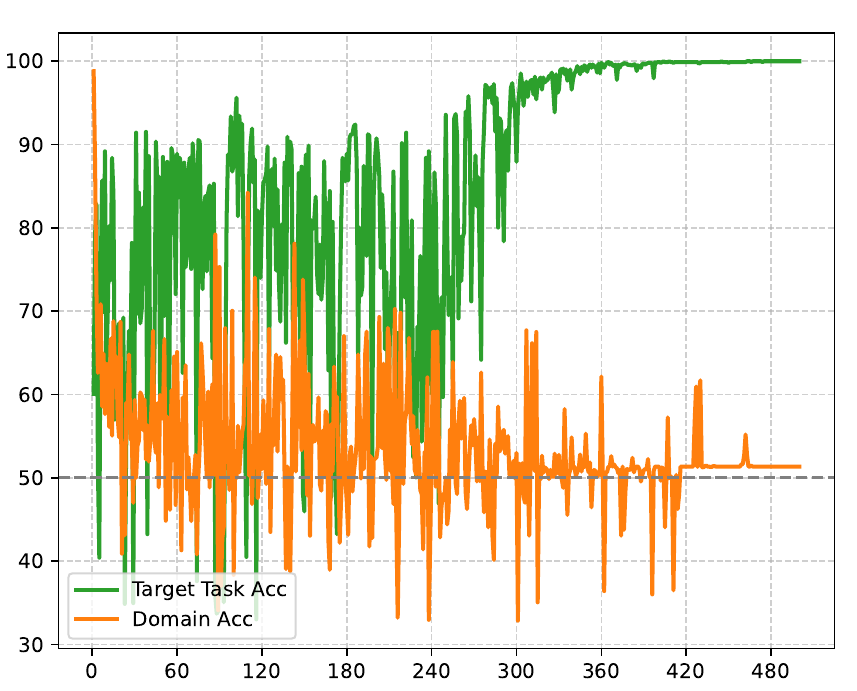}
        \centerline{\small (b) Acc Dynamics}
    \end{minipage}
    \caption{Adversarial dynamics over 500 epochs, showing a stable Nash Equilibrium.}
    \label{fig:training_dynamics}
    \vspace{-0.2cm} 
\end{figure}

Training dynamics over 500 epochs (Fig. \ref{fig:training_dynamics}) provide compelling evidence of a stable Nash Equilibrium. In conventional adversarial networks, the discriminator eventually overpowers the feature extractor, leading to gradient vanishing and feature distortion. Conversely, our task loss drops monotonically and stabilizes near zero. 

Crucially, while target task accuracy converges to near-perfect levels, the internal domain classifier's accuracy converges exactly to the 50\% baseline and remains stable. This indicates that the physics-guided objective acts as a robust regularizer. The adversarial game effectively confuses the discriminator without compromising structural integrity, successfully preventing negative transfer even under prolonged training.

\begin{figure*}[t]
    \centering
    \begin{minipage}{0.30\textwidth}
        \centering
        \includegraphics[width=\linewidth, clip]{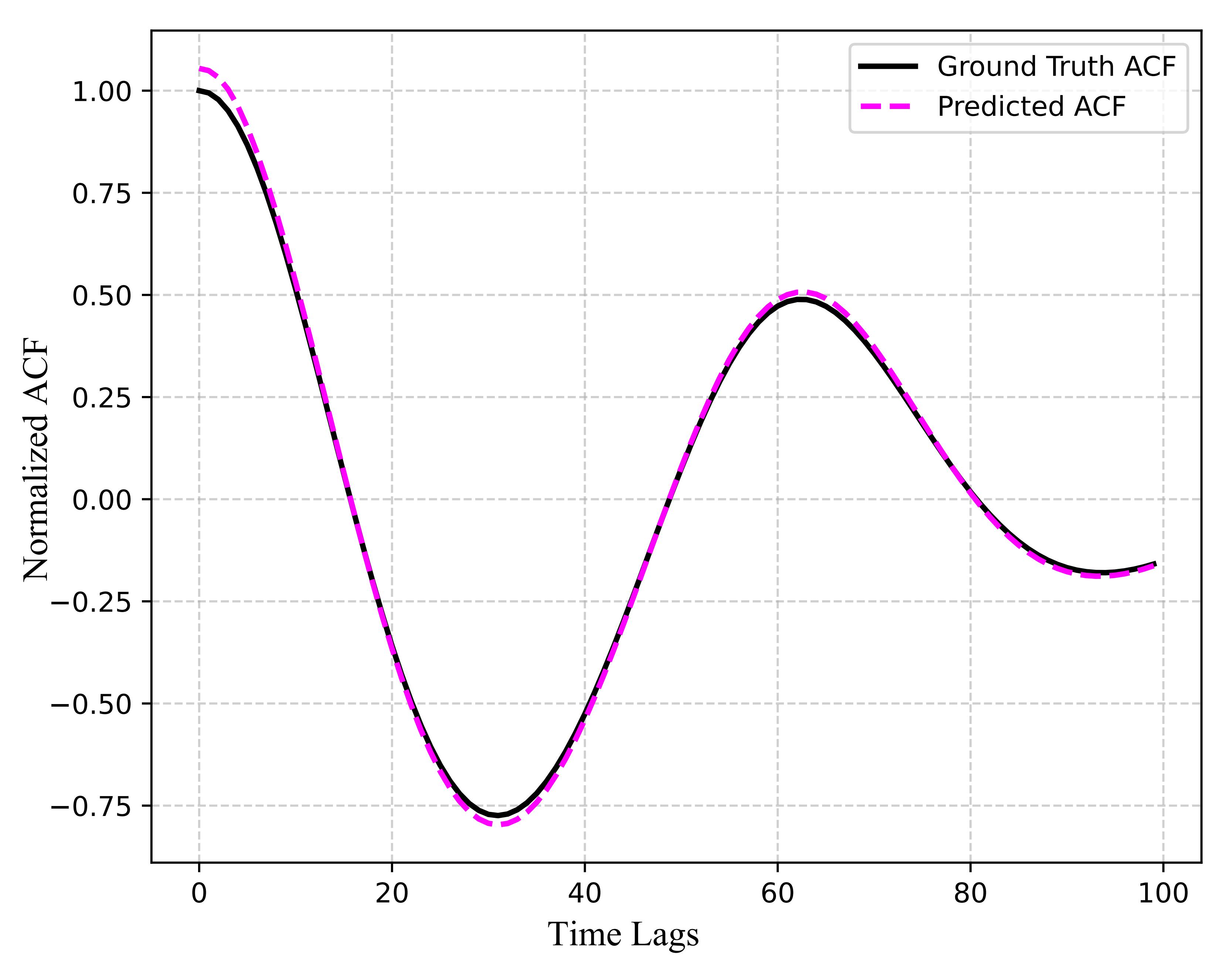}
        \centerline{\small (a) PI-DANN: High-Fidelity ACF}
    \end{minipage}\hfill
    \begin{minipage}{0.34\textwidth}
        \centering
        \includegraphics[width=\linewidth, clip]{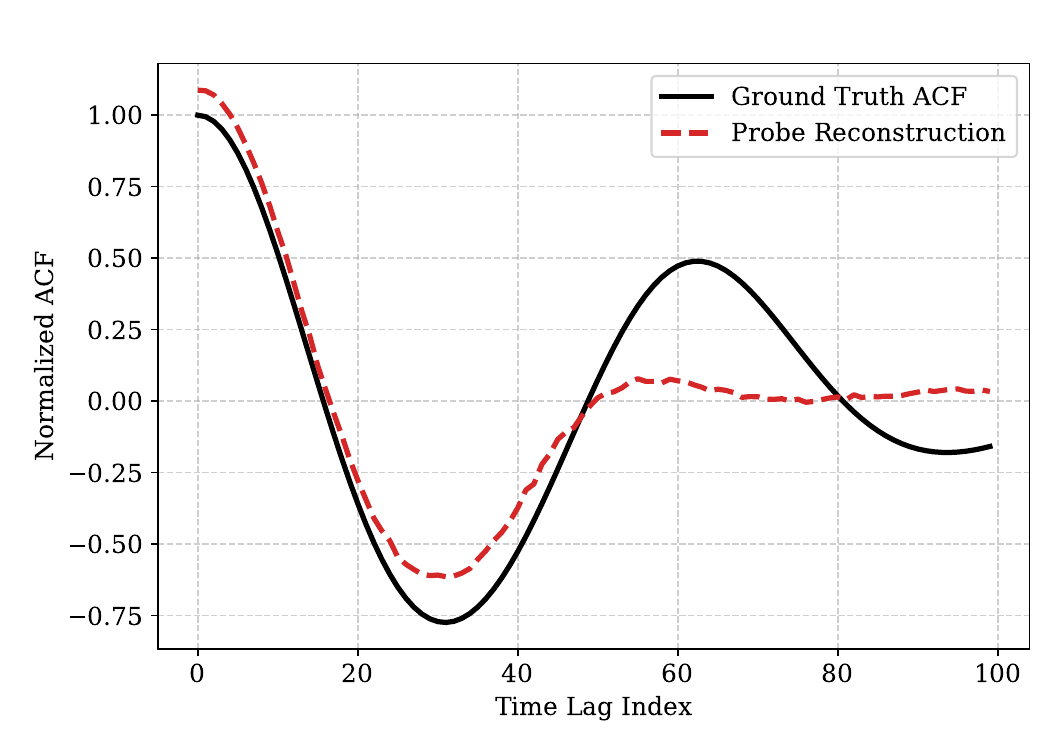}
        \centerline{\small (b) Vanilla DANN: Detached Probe Failure}
    \end{minipage}\hfill
    \begin{minipage}{0.34\textwidth}
        \centering
        \includegraphics[width=\linewidth, clip]{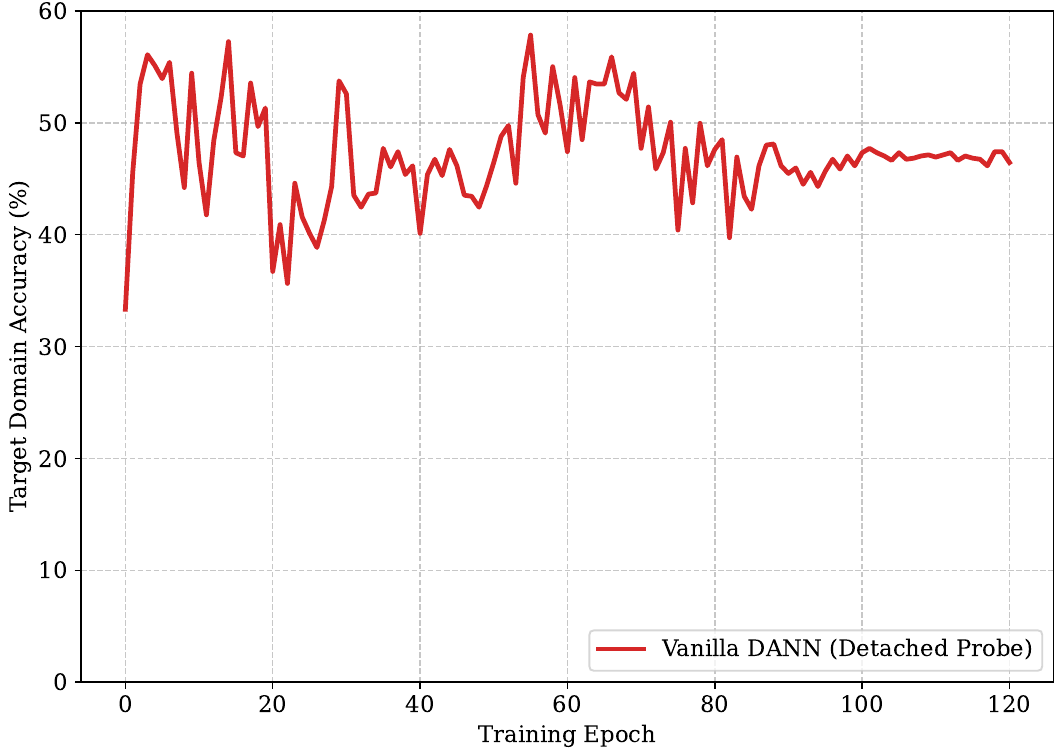}
        \centerline{\small (c) Vanilla DANN: Negative Transfer}
    \end{minipage}
     \vspace{-0.1cm} 
    \caption{Ablation on the physics-informed anchor. }
    \label{fig:physics_ablation}
     \vspace{-0.6cm} 
\end{figure*}


To explicitly verify kinematic preservation, we evaluate the Physics-Informed Regressor. As shown in Fig. \ref{fig:physics_ablation}(a), the predicted ACF curve tightly tracks the Ground Truth ACF $R(\tau)$. Because the ACF encapsulates the periodic mechanics of the Doppler shift $f_D(t)$—specifically, where the peaks and troughs correspond to distinct gait cycles and limb micro-movements—this precise topological alignment mathematically proves our latent space successfully retains invariant kinematic semantics despite extreme adversarial spatial-scrubbing.

The ultimate litmus test for any cross-domain RF sensing system is zero-shot generalizability. We freeze PI-DANN—trained exclusively on Domain 0 and 1—and perform direct inference on the unprecedented Domain 2. 

\begin{figure}[htbp]
    \centering
    \begin{minipage}{0.5\columnwidth}
        \centering
        \includegraphics[width=\linewidth, clip]{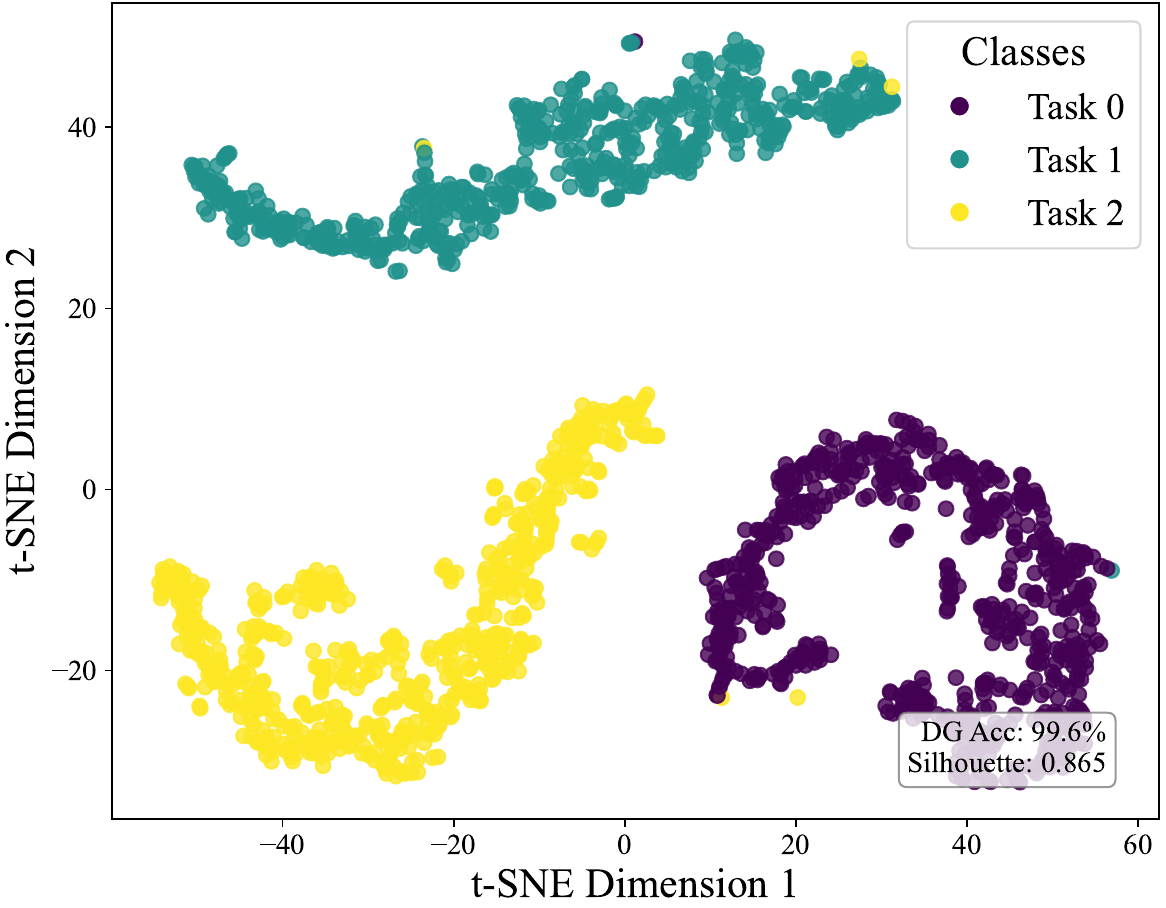}
        \centerline{\small (a) Task Manifold}
    \end{minipage}\hfill
    \begin{minipage}{0.5\columnwidth}
        \centering
        \includegraphics[width=\linewidth, clip]{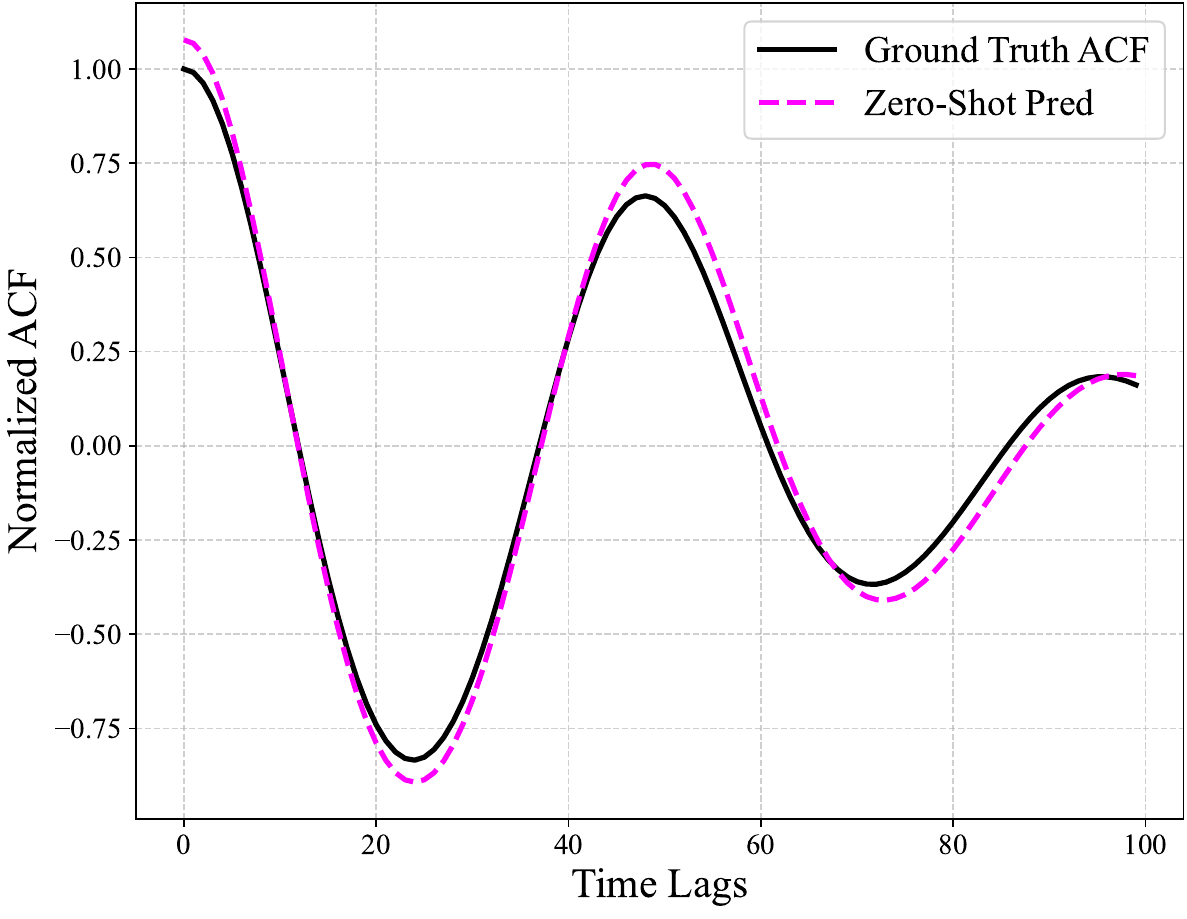}
        \centerline{\small (b) ACF Prediction}
    \end{minipage}
    \vspace{-0.1cm}
    \caption{Zero-Shot Domain Generalization in Domain 2 ($\tau_{\text{rms}} = 30$ ns).}
    \label{fig:zero_shot}
    \vspace{-0.7cm} 
\end{figure}

As explicitly demonstrated in Fig. \ref{fig:zero_shot}(a) and (b), even subjected to a completely novel multipath profile ($\tau_{\text{rms}} = 30$ ns), PI-DANN achieves a striking \textbf{99.6\%} zero-shot task accuracy without any target fine-tuning. This confirms that guided by the physics prior, PI-DANN extracts the universal mechanics of human kinematics. 

It is crucial to emphasize the physical significance of this achievement. Domain 2 introduces completely novel reflection coefficients and scattered signal clusters that drastically alter the CSI amplitude envelope. Purely data-driven models inherently overfit to the source domain's specific constructive and destructive multipath interference patterns. PI-DANN’s success explicitly proves that the ACF physical anchor forces the network to focus on the relative temporal periodicity of human limbs—which remains biomechanically invariant across rooms—rather than memorizing absolute spatial energy distributions.

To demonstrate the absolute necessity of the physical anchor, we ablate against a purely data-driven Vanilla DANN \cite{ganin2016domain}. 

As illustrated in Fig. \ref{fig:physics_ablation}(c), Vanilla DANN suffers from severe \textit{Negative Transfer}. Its target domain accuracy violently oscillates and plummets below 50\%. Furthermore, in the zero-shot Domain 2 test, Vanilla DANN yields a mere \textbf{36.1\%} accuracy, indicating catastrophic model breakdown. 

The fundamental root cause is visually proven by the detached probe in Fig. \ref{fig:physics_ablation}(b). Achieved via a stop-gradient operation ($\mathbf{f}_{\text{probe}} = \text{sg}(\mathbf{f}_{\text{phys}})$), this isolates the physical regressor from backpropagation. Reconstructing the signal purely from unconstrained adversarial features causes the predicted ACF to completely lose its structural periodicity, flatlining rapidly into white noise. This provides unassailable mathematical proof: without a bound physical anchor, pure adversarial games \cite{li2026wivital} aggressively strip away fundamental Doppler semantics, irreversibly destroying them as disposable domain noise and effectively blinding the model to human motion.

Beyond exceptional zero-shot generalization, PI-DANN is optimized for real-world edge deployment. The architectural elegance of our structural disentanglement lies in its asymmetric computational graph. While the Domain Discriminator and Physics-Informed Regressor collaboratively shape the latent manifold during offline training, both branches are entirely detached during real-time online inference. The deployed system executes only the lightweight Spatial CNN, Temporal Transformer, and Task Classifier. This asymmetric design imposes absolutely zero additional latency or memory overhead on resource-constrained Commercial Off-The-Shelf (COTS) Wi-Fi IoT endpoints. Furthermore, because the ACF physical anchor inherently filters out aperiodic stochastic noise, PI-DANN exhibits robust foundational capabilities that can be gracefully extended to multi-target Integrated Sensing and Communications environments via Independent Component Analysis (ICA) in future iterations.
\section{Conclusion}
We identify \textit{Semantic Feature Stripping} as a fundamental bottleneck in cross-domain Wi-Fi sensing. To transcend purely statistical adaptation, we propose PI-DANN, anchoring deep representations to the deterministic Autocorrelation Function (ACF) of kinematic Doppler shifts. Synergizing a Temporal Transformer with a physics-constrained minimax game, PI-DANN isolates stochastic RF noise from physical motion. 

Evaluations show exceptional stability, maintaining a perfect Nash Equilibrium over 500 epochs. By embracing the \textit{A-Distance Paradox}, PI-DANN avoids feature collapse, preserving environmental distinguishability while aligning the task manifold. Consequently, our framework achieves 99.6\% Zero-Shot Generalization accuracy in unseen environments without fine-tuning, establishing a rigorous foundation for environment-agnostic RF sensing.

\bibliographystyle{IEEEtran}
\bibliography{References}
\end{document}